\documentclass[10pt,conference]{IEEEtran}

\usepackage{cite}
\usepackage{amsmath,amssymb,amsfonts}
\usepackage{graphicx}
\usepackage{booktabs}
\usepackage{array}
\usepackage{hyperref}
\usepackage[table]{xcolor}
\usepackage[most]{tcolorbox}
\usepackage{enumitem}
\usepackage{balance}

\newtcolorbox{finding}[1]{
    enhanced,
    breakable,
    colback=black!3,
    colframe=black!15,
    boxrule=0.4pt,
    arc=0.8mm,
    left=1.5mm,
    right=1.5mm,
    top=1mm,
    bottom=1mm,
    before skip=6pt,
    after skip=6pt,
    fonttitle=\bfseries,
    coltitle=black!85,
    title={#1}
}

\makeatletter
\newcommand{\linebreakand}{%
  \end{@IEEEauthorhalign}
  \hfill\mbox{}\par
  \mbox{}\hfill\begin{@IEEEauthorhalign}
}
\makeatother

\def\BibTeX{{\rm B\kern-.05em{\sc i\kern-.025em b}\kern-.08em
    T\kern-.1667em\lower.7ex\hbox{E}\kern-.125emX}}
\begin{document}

\title{Assessing ML Model and Dataset Sampling Practices against Systematic Review Guidelines}

\author{
\IEEEauthorblockN{Alexandra González}
\IEEEauthorblockA{Universitat Politècnica de Catalunya - BarcelonaTech (UPC)\\
Barcelona, Spain\\
alexandra.gonzalez.alvarez@upc.edu}
\and
\IEEEauthorblockN{Quim Motger}
\IEEEauthorblockA{Universitat Politècnica de Catalunya - BarcelonaTech (UPC)\\
Barcelona, Spain\\
joaquim.motger@upc.edu}
\linebreakand
\IEEEauthorblockN{Xavier Franch}
\IEEEauthorblockA{Universitat Politècnica de Catalunya - BarcelonaTech (UPC)\\
Barcelona, Spain\\
xavier.franch@upc.edu}
\and
\IEEEauthorblockN{Silverio Martínez-Fernández}
\IEEEauthorblockA{Universitat Politècnica de Catalunya - BarcelonaTech (UPC)\\
Barcelona, Spain\\
silverio.martinez@upc.edu}
}

\maketitle

\begin{abstract}
\textit{Background:} Machine Learning (ML) assets (i.e., models and datasets) are increasingly used in empirical studies. However, the way in which they are sampled is often treated as an implementation detail rather than as a methodological decision. Without explicit reporting of sampling decisions, others cannot audit or replicate the samples. Systematic review guidelines could provide empirical researchers with a protocol for sampling and reporting ML assets.
\textit{Aims:} We aim to understand to what extent established systematic review guidelines apply to the sampling of models and datasets in current practice, and which methodological issues emerge. 
\textit{Method:} We analysed four studies and mapped their methods to systematic review steps. We also extracted the threats to validity reported by each study, identifying the steps in which they arise and the ones in which they are mitigated. 
\textit{Results:} All analysed studies implicitly follow systematic review guidelines in justifying the need for sampling, selecting assets and extracting data. However, none assesses asset quality, and protocol development and review reporting are never fully documented. 20 of the 26 reported threats (77\%) arise during planning, and 7 (27\%) are only acknowledged, mainly regarding the coverage and evolution of AI registries, as well as asset documentation quality.
\textit{Conclusions:} Our exploratory analysis suggests that systematic review steps can guide model and dataset sampling, making it auditable and replicable, but need adapting to define the unit of analysis, assess asset quality, and account for heterogeneous and evolving AI registries.
\end{abstract}


\section{Introduction}\label{sec:intro}
Empirical Software Engineering (SE) studies increasingly use Machine Learning (ML) assets (i.e., models and datasets) as research inputs. 
Researchers sample them from AI registries such as Hugging Face (HF) to characterise model ecosystems~\cite{yang2025ecosystem, 10.1145/3643991.3644907}, analyse their evolution and maintenance~\cite{castano2024analyzing, castano2026machine}, or examine their documentation and licensing practices~\cite{pepe2024hugging, stalnaker2025empirical}. 
In these studies, the set of sampled assets defines the scope of the findings and constrains their validity. 
However, the way in which assets are identified, selected, and analysed is often treated as an implementation detail rather than as a systematic method~\cite{castano2024lessons}. Without explicit reporting of key sampling decisions, such as the queries and criteria used to retrieve and filter the assets, the date and access method of the registry snapshot, or how the claims in asset documentation were verified, others cannot audit or replicate the sample.

For publications, systematic review guidelines provide this rigour~\cite{brereton2007lessons, kitchenham2007guidelines, petersen2008systematic, PETERSEN20151, garousi2019guidelines, cartaxo2020rapid}. 
A predefined protocol, a replicable search strategy, selection criteria, quality assessment, and structured reporting make methodological decisions transparent and support auditability and replication.
ML assets, however, raise particular issues. 
AI registries expose heterogeneous metadata and access methods~\cite{10309923}, while assets are continuously added and re-documented~\cite{castano2026machine}, and their documentation is frequently incomplete~\cite{oreamuno2024state, pepe2024hugging}. 
While process guidelines exist for mining software repositories~\cite{vidoni2022systematic}, it remains unclear to what extent systematic review guidelines apply to ML asset sampling.

In this paper, we aim to understand to what extent systematic review guidelines apply to model and dataset sampling in current practice, and which methodological issues emerge. 
We conducted an exploratory meta-research study on ML asset sampling~\cite{storey2020software, ralph2020empirical}, analysing four studies selected through purposive sampling~\cite{Baltes2022} to maximise heterogeneity in study design, sampling source, and asset type. 
We mapped the methods of each study to the steps of systematic reviews, and their reported threats to validity to the steps in which they arise and are mitigated. Our coding spreadsheet and scripts are available in the replication package~\cite{replication_package}.

The remainder of this paper is organised as follows. 
Section~\ref{sec:background} introduces systematic review guidelines and discusses why existing guidelines do not fully fit ML assets.
Section~\ref{sec:method} describes our methodology, and Section~\ref{sec:results} reports the results. 
Section~\ref{sec:discussion} discusses them, Section~\ref{sec:limitations} addresses limitations, and Section~\ref{sec:conclusion} concludes the paper.

\section{Background}\label{sec:background}
Systematic Literature Reviews (SLRs)~\cite{kitchenham2007guidelines, brereton2007lessons} are a well-established method to synthesise evidence in SE through an auditable and replicable protocol. The process is organised into three phases: (i) plan, where the need for a review is justified, the research questions are defined, and the protocol is developed and validated; (ii) conduct, where primary studies are identified through a predefined search, selected with inclusion and exclusion criteria, assessed for quality, and their data extracted and synthesised; and (iii) document, where the review process and results are reported. 

Several adaptations of the SLR process change where and how studies are searched, aspects that are also relevant to ML asset sampling. Systematic mapping studies (SMSs)~\cite{petersen2008systematic, PETERSEN20151} aim to build a classification scheme to structure an SE field of interest. Multivocal literature reviews~\cite{garousi_need_2016, garousi2019guidelines} extend SLRs by including grey literature (i.e., non-published or non-peer-reviewed sources) in addition to white literature (i.e., published sources). Additionally, snowballing~\cite{wohlin2014guidelines} complements the primary search by following the reference lists of the selected papers (backward) and the papers citing them (forward). 

Other adaptations, such as rapid reviews~\cite{cartaxo2020rapid}, simplify or omit SLR steps to deliver evidence in less time. This trade-off between rigour and effort is also relevant for ML assets, as AI registries host very large and growing numbers of them.

Sampling models and datasets from AI registries also shares features with Mining Software Repositories (MSR) studies~\cite{hassan2008road, vidoni2022systematic}, in which researchers sample artefacts from large and evolving platforms. In both cases, the sampling frame (e.g., the assets listed in an AI registry) limits the population to which the findings generalise. Baltes and Ralph~\cite{Baltes2022} review sampling practices in SE and propose guidelines for conducting, presenting, and evaluating sampling, noting that sampling and representativeness are often misunderstood.

However, existing guidelines do not fully account for the characteristics of ML assets. Unlike papers, which are relatively static records, models and datasets evolve through continuous versioning. Their quality also requires different forms of assessment: rather than methodological rigour, it concerns the verifiability of the documented claims, asset lineage, and empirical assessment (e.g., benchmark performance for models and bias assessments for datasets). Similarly, their impact is reflected in downloads, likes, and dependencies on other assets (e.g., the base models and datasets they build upon, and assets built upon them), whereas the impact of papers is commonly assessed through bibliographic citations. Moreover, SLR searches rely on indexed bibliographic sources (e.g., Scopus, IEEE Xplore, ACM Digital Library), while MSR sampling guidelines target software artefacts rather than ML assets. Neither specifies how to systematically sample models and datasets from AI registries. Therefore, we adopt systematic review steps as the reference framework for examining how current studies sample ML assets.

Furthermore, this framework helps locate methodological issues in current ML asset sampling strategies. Studies sampling ML assets report threats to validity rooted in their sampling decisions, such as relying on a single AI registry, sampling a snapshot of a continuously evolving ecosystem, or depending on incomplete asset documentation~\cite{castano2024lessons}. Mapping each threat to the step in which it arises and the step in which it is mitigated can reveal which steps current strategies leave uncovered and where researchers compensate for these gaps~\cite{AMPATZOGLOU2019201}.

\section{Methodology}\label{sec:method}
In this section, we specify the research goal and questions (RQs), describe the selection of studies, and explain how we collected and analysed data to answer each RQ.

\subsection{Research Objectives}
Our goal is to analyse \textit{ML asset sampling strategies} for the purpose of \textit{their characterisation} with respect to \textit{systematic review steps and threats to validity} from the point of view of \textit{SE researchers} in the context of \textit{empirical SE studies}. To this end, we raise the following RQs:

\begin{itemize}
    \item \textbf{RQ1:} To what extent do empirical SE studies address the steps of systematic review guidelines when sampling ML assets?
    \item \textbf{RQ2:} Which methodological issues are reported as validity threats, at which steps do they arise, and how are they mitigated?
\end{itemize}

\subsection{Study Selection}
We selected four empirical SE studies that sampled ML assets as research inputs through purposive sampling~\cite{Baltes2022}. We aimed for heterogeneity in study design, sampling source, and asset type, as these shape how assets are searched, accessed, and documented. 
As summarised in Table~\ref{tab:studies}, the sample covers different study designs, sampling sources, and asset types. Specifically, two studies mine the HF API to sample models (S1) or models and datasets (S4), one is an SMS that identifies datasets from the literature (S2), and one is a case study that samples models from a public HF dump (S3). The table also reports the number of sampled assets, which varies widely across studies, and the asset sampling dates, which range from 2023 to 2026.

\begin{table}[!htb]
    \caption{Overview of the analysed studies}
    \label{tab:studies}
    \centering
    \footnotesize
    \setlength{\tabcolsep}{2pt}
    \begin{tabular*}{\columnwidth}{@{\extracolsep{\fill}}l l l l r r@{}}
    \toprule
    \textbf{ID} & \textbf{Study design~\cite{ralph2020empirical}} & \textbf{Source} & \textbf{Sampling date} & \textbf{Models} & \textbf{Datasets} \\
    \midrule
    S1~\cite{gonzalez2025cataloguing} & Repository mining & HF API  & May 2026 & 5,027 & -- \\
    S2~\cite{motger2025share} & Mapping study & Literature & Sep 2025 & -- & 62 \\
    S3~\cite{di2024automated} & Case study & HF dump & Oct 2023 & 135,915 & -- \\
    S4~\cite{yang2025ecosystem} & Repository mining & HF API  & Aug 2023 & 366 & 73 \\
    \bottomrule
    \end{tabular*}
\end{table}

\subsection{Coverage of Systematic Review Steps in ML Asset Sampling}
To address RQ1, we mapped the methods described in each study to the steps of systematic reviews, i.e., the plan (P1--P4), conduct (C1--C6), and document (D1) phases of the SLR process~\cite{brereton2007lessons, kitchenham2007guidelines}, with snowballing as secondary search~\cite{wohlin2014guidelines}. For each step, we assessed whether it was addressed in each study, taking into account aspects specific to ML assets when interpreting it. In the \textbf{plan phase}, this meant examining whether the methodology specified the target registries, how their data was accessed, and whether the selection criteria covered asset-specific characteristics. In the \textbf{conduct phase}, we checked whether the search was reported in a replicable way and whether quality assessment examined the verifiability of asset claims. In the \textbf{document phase}, we looked at whether authors reported the rationale behind the sampling decisions and any deviations from the plan.

Two of the authors manually and independently assigned each study and step one of three labels: \textbf{addressed} when the study describes the step in enough detail to be understood and replicated; \textbf{partially addressed} when only some components of the step were covered, or they were reported with insufficient detail; or \textbf{not addressed} when no evidence of the step was found in the paper. We computed inter-rater agreement per study using Cohen's kappa~\cite{cohen1960coefficient}, obtaining substantial agreement for S1, moderate for S2, and almost perfect for S3 and S4, following the interpretation of Landis and Koch~\cite{landis1977measurement}. The agreement was the lowest for S2, as its datasets were sampled transitively via papers rather than by querying a registry, which made it harder to decide how each step applied. After this round of annotation, the two annotators held a discussion session and resolved all disagreements until reaching consensus.

\subsection{Extracting Threats to Validity}
For RQ2, one author manually extracted verbatim all threats reported in each study's threats to validity section, together with the mitigation strategies applied, when available. Following the same approach as in RQ1, the same two authors independently recorded the status of each threat as reported by the study: \textbf{mitigated} when the study describes a strategy that addresses the threat, \textbf{partially mitigated} when the study states that the strategy only covers part of it, or \textbf{acknowledged only} when the study declares the threat but leaves it unaddressed or deferred to future work. 

Since threats shared common underlying concepts, the same two authors manually and independently grouped similar threats into common threat types based on their conceptual similarities. Then, they mapped each threat to the step in which it arose, and each mitigation to the step in which it was applied. For both tasks, disagreements were resolved through discussion.

\section{Results}\label{sec:results}

\subsection{To what extent do empirical SE studies address the steps of systematic review guidelines when sampling ML assets? (RQ1)}
\begin{figure}[!htb]
    \centering
    \includegraphics[width=1\linewidth]{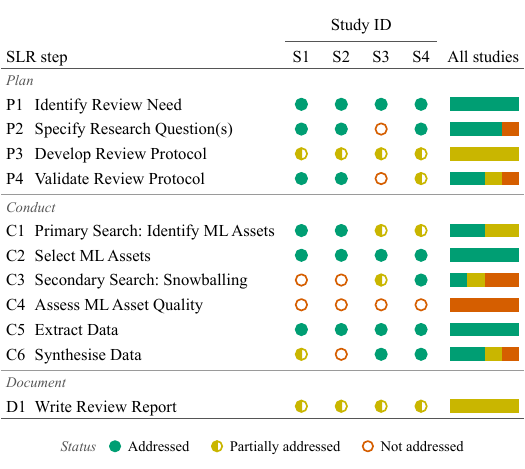}
    \caption{Systematic review steps addressed by study, grouped by phase.}
    \label{fig:alignment_matrix}
\end{figure}

Coverage is uneven across systematic review steps: only identifying the review need (P1), selecting ML assets (C2), and extracting data (C5) are addressed by all of them, while developing the review protocol (P3) and writing the review report (D1) are always partial, as shown in Figure~\ref{fig:alignment_matrix}. One step is \textbf{never addressed}: assessing ML asset quality (C4), as no study verifies asset claims. Coverage is similar across studies: S1, S2, and S4 fully address six steps each, whereas S3 addresses four. 

\subsubsection{\textbf{Plan}} All studies justify the need to sample ML assets (P1), and all but S3 define \textit{asset-oriented RQs} (P2), i.e., focused on the identification, selection, or characterisation of assets. 
The development of the review protocol (P3) is partially addressed in all studies. S1, S3, and S4 specify the \textit{registry} (e.g., HF) and \textit{access strategy} (e.g., API, dump), whereas S2 searches the literature and thus reports no AI registry access. All four studies report some \textit{asset-specific selection criteria} (e.g., scope, maintenance). However, none of them report a plan for an \textit{asset quality assessment strategy} (e.g., how verifiability, internal validity, and external validity of assets will be evaluated). In contrast, all studies report a \textit{data extraction and synthesis strategy} (e.g., which attributes and dependencies to extract, and how to synthesise them), and a partial \textit{dissemination strategy} (e.g., reporting guidelines, versioning practices). 
Protocol validation (P4) is fully reported in S1, through human and LLM validation, and in S2, through refinement of the search strategy. 

\subsubsection{\textbf{Conduct}} The primary search (C1) is fully addressed only in S1 and S2. All studies report \textit{query formulation} and \textit{search execution}, but only S1 and S2 perform \textit{asset deduplication} (i.e., removing duplicate or near-duplicate entries in the sample representing the same asset). Selection (C2) is fully reported in the four studies, including the application of the inclusion and exclusion criteria defined in P3. Regarding secondary search (C3), only S4 fully addresses this step by applying \textit{backward snowballing} to identify training datasets and base models, as well as upstream datasets, and \textit{forward snowballing} to identify model derivatives (e.g., fine-tuned, quantised, adapters) and models that use each dataset. S3 partially covers C3 through \textit{forward snowballing} based on lexical similarity between asset names. As for quality assessment (C4), none of the studies verify the claims made in the model or dataset documentation. Data extraction (C5) is fully addressed in all studies, whereas data synthesis (C6) is explicitly reported in S3 and S4, which provide details on aggregation and normalisation. 

\subsubsection{\textbf{Document}} D1 is partially addressed for all studies. Although the authors document their methodology and threats to validity in the papers or replication packages, these materials are not written as a formal, structured review report. 

\begin{finding}{Findings for RQ1}
    \begin{enumerate}[label=\textbf{F1.\arabic*},leftmargin=*]
        \item Coverage is uneven across systematic review steps, with incomplete protocol development (P3) and review reporting (D1) across all studies. 
        \item Secondary search (C3) is limited: only S4 fully applies backward and forward snowballing.
        \item No study assesses asset quality (C4).
    \end{enumerate}
\end{finding}

\subsection{Which methodological issues are reported as validity threats, at which steps do they arise, and how are they mitigated? (RQ2)}
\begin{figure}[!htb]
    \centering 
    \includegraphics[width=1\linewidth]{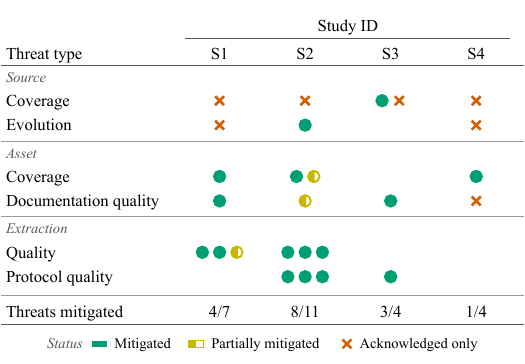}
    \caption{Threats to validity reported by each study.}
    \label{fig:threats}
\end{figure}

Figure~\ref{fig:threats} illustrates the threats to validity reported by the authors of the analysed studies. In total, we identified 26 threats, which we grouped into three families: eight \textbf{source threats} (\textit{coverage} and \textit{evolution} of the AI registries), eight \textbf{asset threats} (\textit{coverage} and \textit{quality} of asset documentation), and ten \textbf{extraction threats} (\textit{quality} of the extraction and of the \textit{extraction protocol}). By validity type, the study authors classified 10 threats as internal, 7 as external, 4 as conclusion, and 5 as construct.

When mapped to the systematic review steps, 20 threats ($77\%$) originate in planning, 6 in conduct ($23\%$), and none during the document phase. Regarding mitigations, 11 strategies were applied in planning, 1 in conduct, and 7 in the document phase. The remaining acknowledged threats are not mitigated.

Overall, 16 of the 26 threats ($62\%$) are \textbf{mitigated} in the studies. Specifically, S1 addresses incomplete documentation \textit{(asset documentation quality)} by incorporating additional sources of evidence. S2 addresses selection and extraction bias \textit{(extraction quality)} as well as time-dependency threats \textit{(source evolution)}. As for S3, the authors mitigate the threat posed by the quality of the employed dump \textit{(asset documentation quality)} by applying standard filtering. Regarding S4, identifying additional datasets and models \textit{(asset coverage)} is mitigated using snowballing.

Three threats ($12\%$) are only \textbf{partially mitigated}: \textit{extraction quality} in S1 regarding missing expert validation; \textit{asset coverage} in S2, as inaccessible datasets are less likely to be inspected in depth; and \textit{asset documentation quality} in S2, due to potential misclassification when dataset documentation omits key properties.

Notably, seven threats ($27\%$), all arising at step P3, are simply \textbf{acknowledged}, without any mitigation strategy applied. These are related to \textit{source coverage (S1, S2, S3, S4)}, since other AI registries may host relevant assets; \textit{source evolution (S1, S4)}, as changes in the platform structure, documentation practices or ecosystem patterns may affect the applicability of the findings; and \textit{asset documentation quality (S4)}, because missing or incomplete documentation makes sampling challenging. 

\begin{finding}{Findings for RQ2}
    \begin{enumerate}[label=\textbf{F2.\arabic*},leftmargin=*]
        \item Selected studies report 26 threats, spread across source (8), asset (8) and extraction (10) concerns.
        \item 20 of 26 threats ($77\%$) arise during planning and none during documentation.
        \item 7 of 26 threats ($27\%$) are only acknowledged and relate to the \textit{coverage} and \textit{evolution} of AI registries and to the \textit{quality of asset documentation}.
    \end{enumerate}
\end{finding}

\section{Discussion}\label{sec:discussion}
We first discuss which aspects of literature reviews can be retained, then examine how the specific characteristics of ML assets require adapting certain steps, and finally consider the implications for researchers and AI registries.

\subsection{What transfers from systematic reviews of scientific papers}
The steps that all four studies address are those whose execution is independent of the type of primary study: justifying why a systematic review is needed (P1), applying inclusion and exclusion criteria to select the assets (C2), and extracting the data (C5). Justifying the need rests on the research gap rather than on the nature of the candidates, whereas selection and extraction apply predefined criteria to a set of candidates, whether these are papers or ML assets. This suggests that the overall structure of a systematic review can be preserved, although some steps may need to be adapted to account for the specific characteristics of ML assets.

\subsection{Where ML assets differ from papers}
In a systematic review of scientific papers, the \textbf{unit of analysis} is a document, typically an academic publication or a grey literature source. In contrast, for ML assets, the information may come from an AI registry entry (S1, S3, S4) or a publication describing the asset (S2). This choice changes the way search (C1, C3) is conducted. If the primary study is a registry entry, the primary search (C1) queries the metadata of the registry and snowballing (C3) follows the dependencies between assets (e.g., base models, fine-tuned versions, training datasets). If it is a publication, the search (C1) queries bibliographic sources and samples the assets from them, and a secondary search (C3) may inspect citations. Moreover, an ML asset evolves over time and is not a self-contained document, as it comprises the asset itself, its documentation, and, in some cases, a publication describing it. Therefore, the primary study must be defined explicitly before applying the steps of the review.

Once the primary study is defined, its \textbf{quality} (C4) cannot be assessed in the same way as that of a paper. For ML assets, researchers should evaluate the reliability of the information provided, including lineage or training data. Model and dataset cards~\cite{mitchell2019model,gebru2021datasheets} provide a starting point, as their completeness can be checked, but this does not guarantee the accuracy of their content. Researchers may also exclude undocumented or poorly documented assets during selection (C2), as documentation is frequently incomplete or missing~\cite{liang2024s, oreamuno2024state}.

\textbf{Sources} also differ. Systematic reviews reduce coverage risk by combining several bibliographic databases or grey literature~\cite{garousi2019guidelines}. Covering several AI registries is harder, as their metadata and access methods are heterogeneous~\cite{10309923}, so assets must be compared and deduplicated across sources (C1)~\cite{gonzalez2025cataloguing}.

The continuous \textbf{evolution} of ML assets makes AI registries less stable than bibliographic databases. In the latter, documents, such as preprints or grey literature, are updated, but a published paper remains a fixed record. In contrast, registries continuously change, as assets are added, renamed, removed, and re-documented~\cite{castano2026machine}. Therefore, the protocol (P3) should specify the date and access method of the search, and the report (D1) should document the snapshot of the registry that was sampled.

\subsection{Implications}
For \textbf{researchers}, sampling ML assets should follow a systematic methodology, with clearly documented decisions. Reporting should go beyond specifying the source registries and their access strategies. Researchers should also document the decisions made throughout the process, including the selection criteria applied, whether claims made about the sampled assets require further assessment, and whether secondary searches could help explore the broader asset ecosystem. 

For \textbf{AI registries}, the lessons suggest that rigorous sampling would be facilitated if they established shared conventions to homogenise metadata fields across registries~\cite{10309923}, identify similar assets (e.g., duplicates or derivatives), and provided verifiable documentation fields, so that the claims made about an asset can be checked. 

\section{Limitations}\label{sec:limitations}
Following Storey et al.~\cite{storey2020software}, we discuss the limitations of our study using the Total Quality Framework~\cite{roller2015applied}, which comprises four dimensions: credibility, analysability, transparency, and usefulness.

\textbf{Credibility} (completeness and accuracy of data gathering). The findings presented are based on four studies and may not generalise to the broader population of ML asset sampling studies. As a mitigation, we maximised heterogeneity in study type (repository mining, case study, and SMS), asset access (registry API, registry dump, and literature), and target assets (models, datasets, or both). Moreover, for RQ1, a step that we classify as not addressed may have been carried out but not reported. Similarly, for RQ2 we only extracted the threats reported by the authors, which avoids imposing our interpretation but misses undocumented threats. 

\textbf{Analysability} (accuracy of analysis and interpretation). Mapping the studies and their threats to systematic review steps involved human judgement, which introduces subjectivity. To reduce researcher bias, two authors independently coded all studies and threats, documented the rationale for each decision, and resolved disagreements through discussion. Additionally, as we analysed four studies in depth, our observations are descriptive rather than statistical.

\textbf{Transparency} (presentation of the results). We release a replication package~\cite{replication_package} with the coding spreadsheet, the ratings of both annotators with their rationale, the threats extracted from each study, and the scripts used to generate the figures. This allows readers to trace each observation to the original papers.

\textbf{Usefulness} (applicability of the findings). Our findings are exploratory and limited to the four analysed studies, so we do not claim that they generalise. Nevertheless, they provide researchers with a practical basis for sampling ML assets.

\section{Conclusion and Future Work}\label{sec:conclusion}
We analysed how four studies document model and dataset sampling against systematic review steps, and found that all justify the need for a review, select the assets, and extract data. However, none of them verify asset claims, and only S4 fully performs a secondary search through forward and backward snowballing. Moreover, protocol development and review reporting are never fully documented. Of the 26 reported threats across the four studies, $77\%$ arise in planning, and none in documentation, while $27\%$ are only acknowledged. These findings suggest that, in the four studies we analysed, ML asset sampling is partially reported as an auditable method.

Future work will focus on developing a framework to guide researchers in sampling models and datasets systematically. The framework will address the challenges identified in this study and promote more transparent and replicable practices. We also plan to evaluate it on a larger set of studies.

\section*{Data Availability}
The coding spreadsheet with human ratings and comments for each study, along with the scripts used to generate the figures, is available in a replication package~\cite{replication_package}.

\section*{Acknowledgment}
This work was supported by the FI-STEP predoctoral fellowship (grant no. 2025 STEP 00407) awarded by AGAUR (Government of Catalonia) and co-funded by the European Social Fund Plus (FSE+) of Catalonia 2021–2027, and by Grant PID2024-156019OB-I00 funded by MICIU/AEI/10.13039/501100011033 and by ERDF, EU.

\balance
\bibliographystyle{IEEEtran}
\bibliography{references}

\end{document}